%% file: main.tex
\documentclass[11pt,letterpaper]{article}
\usepackage[T1]{fontenc}
\usepackage[margin=0.75in]{geometry}
\usepackage{times}
\usepackage{graphicx,amsmath,amssymb,bm,booktabs,tabularx}
\usepackage{xspace}
\usepackage[dvipsnames]{xcolor}
\usepackage{algorithm}
\usepackage{algpseudocode}
\usepackage[numbers,sort&compress]{natbib}
\usepackage[hyphens]{url}
\usepackage[format=plain,labelsep=period,font=small]{caption}
\usepackage{placeins}
\definecolor{linkblue}{rgb}{0.12,0.25,0.45}
\usepackage[breaklinks,colorlinks,allcolors=linkblue,bookmarksnumbered]{hyperref}
\newcommand{\sys}{ZSHSI\xspace}

\title{ZSHSI: Zero-Shot Hyperspectral Compression\\via Spectral Dimensionality Reduction}
\input{authors}
\date{}
\hypersetup{pdftitle={ZSHSI: Zero-Shot Hyperspectral Compression via Spectral Dimensionality Reduction}}
\begin{document}
\raggedbottom
\maketitle
\input{sections/main_abstract}
\input{sections/main_introduction}

\FloatBarrier
\input{sections/main_related_work}
\input{sections/main_method}
\FloatBarrier
\input{sections/main_experiments}
\FloatBarrier
\input{sections/main_conclusion}
\clearpage
{\small
\bibliographystyle{ieeenat_fullname}
\bibliography{references}}
\clearpage
\appendix
\setcounter{figure}{0}
\setcounter{table}{0}
\setcounter{equation}{0}
\renewcommand{\thefigure}{A\arabic{figure}}
\renewcommand{\thetable}{A\arabic{table}}
\renewcommand{\theequation}{A\arabic{equation}}
\renewcommand{\theHfigure}{appendix.\arabic{figure}}
\renewcommand{\theHtable}{appendix.\arabic{table}}
\renewcommand{\theHequation}{appendix.\arabic{equation}}
\input{sections/supp_channel}
\FloatBarrier
\input{sections/supp_rdo}
\FloatBarrier
\input{sections/supp_hp_psnr}
\FloatBarrier
\input{sections/supp_inr_psnr}
\end{document}

%% file: authors.tex
\author{Mengyu Zhao$^{1}$\thanks{Corresponding author. Email: \href{mailto:mykzhao@gmail.com}{mykzhao@gmail.com}.} \quad Yongyu Xie$^{2}$ \quad Ali Zafari$^{1}$ \quad Shirin Jalali$^{1}$\\[0.4em]
\small $^{1}$Rutgers University \quad $^{2}$Georgia Institute of Technology}
\hypersetup{pdfauthor={Mengyu Zhao, Yongyu Xie, Ali Zafari, Shirin Jalali}}

%% file: sections/main_abstract.tex
\begin{abstract}

Hyperspectral images (HSIs) capture scene information across numerous spectral bands, exhibiting strong spectral redundancy that can be exploited for compression.
We propose ZSHSI, a zero-shot HSI compression framework that combines PCA-based spectral dimensionality reduction with two neural coding interfaces, without requiring external HSI training data.
PCA transforms the original HSI into a small number of spatial coefficient maps, which are compressed using either pretrained or per-image neural codecs.
For pretrained coding, we develop a coefficient-map-level rate-distortion optimization (RDO) scheme to select the coding model and quality level for each map, or skip it, based on reconstructed-HSI distortion and bitrate.
For per-image coding, we adapt per-image neural codecs to jointly encode coefficient maps using shared latent representations and network parameters optimized under an HSI-domain rate-distortion objective.
We evaluate ZSHSI on four natural-image datasets and four remote-sensing scenes against conventional, RGB-based, and HSI-specific compression baselines.
Across the evaluated datasets and scenes, both coding interfaces achieve improved PSNR relative to competing baselines in their respective comparisons over common bitrate ranges.
Ablation studies further show that RDO is critical to realizing the benefits of PCA-based compression and reduces sensitivity to the number of retained principal components at low bitrates.

\end{abstract}

%% file: sections/main_introduction.tex
\section{Introduction}
\label{sec:intro}
Hyperspectral images (HSIs) capture detailed spectral information across numerous wavelength bands at each pixel, supporting applications in remote sensing, material identification, and scientific imaging.
Their high spectral dimensionality results in large data volumes, while strong correlations across spectral bands introduce substantial redundancy that can be exploited for compression.
Efficient HSI compression is therefore important for reducing storage and transmission costs.
Existing HSI compression methods range from traditional predictive and transform-based techniques to recent learning-based approaches that learn spatial-spectral representations~\cite{liu2025losslessReview,saeed2026review,shi2024hiner,shi2025compression,li2025lorsgs,zhang2026lrgs,liu2025gshsi}.

Compared to HSI compression, learning-based compression for RGB images has been more extensively studied, resulting in a wide range of neural codecs.
These codecs generally follow two approaches.
Pretrained codecs~\cite{balle2017endtoend,balle2018hyperprior,minnen2018joint,he2022elic,feng2025linear} learn compression models from large image datasets and apply the trained models to unseen images.
Per-image codecs~\cite{ladune2023coolchic,c3_neural_compression,ladune2026coolchic5}, on the other hand, optimize image-specific neural representations for each input image.
Despite their different coding mechanisms, both approaches are primarily designed for RGB images.
This raises a research question: how can we adapt these existing neural codecs to HSI compression and exploit their respective characteristics to improve compression performance?

\begin{figure}[!htbp]
\centering\includegraphics[width=0.72\linewidth,trim=0 9bp 0 0,clip]{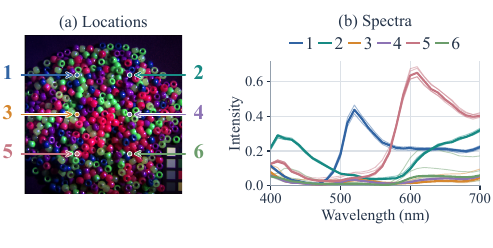}
\caption{\textbf{Spatial-spectral structure in a hyperspectral image.}
(a) Six sampled locations in the CAVE \textit{beads} scene, marked by numbered arrows.
(b) Spectra of each sampled pixel (bold) and its four spatial neighbors (faint), with matching colors across panels.
Nearby pixels exhibit similar spectral profiles.}
\label{fig:motivation}
\end{figure}

\vspace{-1pt}

\begin{figure}[!htbp]
\centering\includegraphics[width=\linewidth]{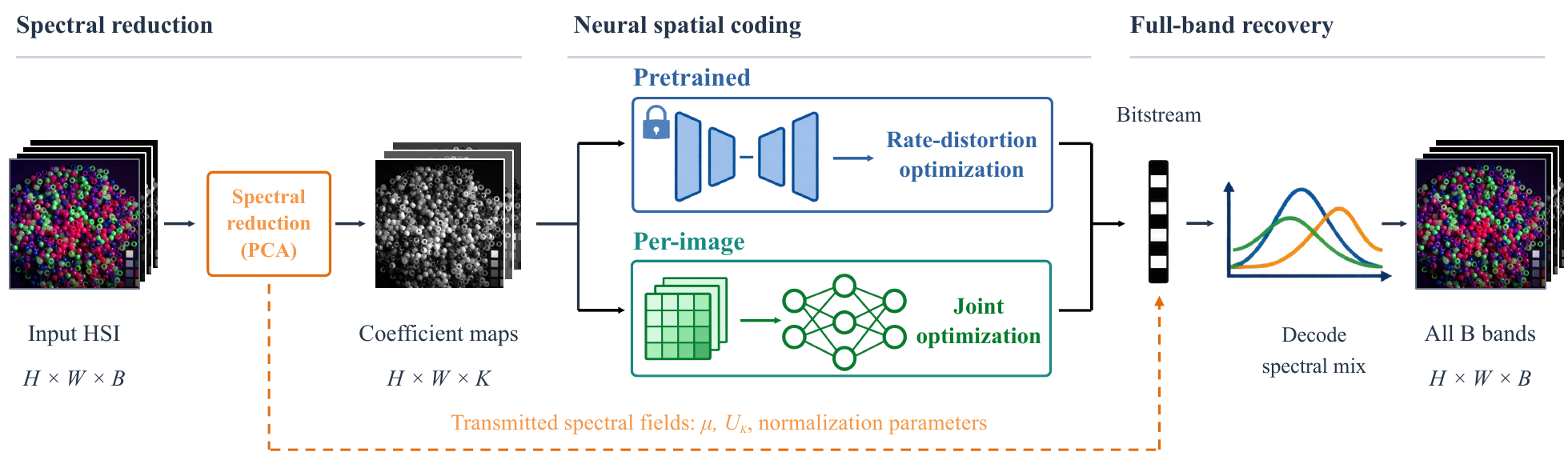}
\caption{\textbf{ZSHSI: spectral dimensionality reduction and two neural coding interfaces.} A spectral subspace produces $K$ coefficient maps at full spatial resolution. The pretrained route selects map-specific coding states. The per-image route jointly fits one coefficient codec. Both optimize reconstructed-HSI distortion and transmitted rate, then recover all $B$ bands. PCA instantiates the spectral subspace in our experiments.}
\label{fig:framework}
\end{figure}

Unlike RGB images with only three color channels, HSIs exhibit substantial spectral redundancy across their numerous wavelength bands.
This redundancy allows the spectra of different pixels to be represented using a common set of spectral basis vectors, as shown in Fig.~\ref{fig:motivation}.
Principal component analysis (PCA)~\cite{jolliffe2016pca} exploits this property by identifying principal spectral directions across pixels and retaining the $K$ most significant basis vectors.
Each pixel's $B$-dimensional spectrum is then projected onto these $K$ basis vectors ($K < B$), producing $K$ coefficients per pixel.
The coefficients associated with each basis vector across all pixels form a spatial coefficient map, reducing the original $B$ spectral bands to $K$ coefficient maps while preserving the spatial dimensions.

Building on this representation, we propose \sys, a zero-shot HSI compression framework with two neural coding interfaces, as illustrated in Fig.~\ref{fig:framework}.
For pretrained neural coding, \sys-HP leverages Hyperprior models~\cite{balle2018hyperprior,minnen2018joint} pretrained on RGB images.
To accommodate their three-channel input, we repeat each PCA coefficient map three times and compress the maps independently using the pretrained models without modifying their architectures or weights. We formulate a joint rate-distortion optimization (RDO) problem to select coding options across coefficient maps based on reconstructed-HSI distortion and bitrate. Since exhaustively searching all possible coding configurations is computationally infeasible, we develop an efficient coefficient-map-level coordinate descent scheme that iteratively selects the coding model and quality level for each map, or skips it. This enables adaptive bit allocation across coefficient maps to improve HSI compression performance.

For per-image neural coding, \sys-INR builds on implicit neural representation (INR)-based compression~\cite{ladune2023coolchic,ladune2026coolchic5}.
Unlike pretrained codecs, per-image codecs optimize their neural representations for each input image, allowing their architectures to be adapted to the coefficient-map representation.
We therefore modify the synthesis network to jointly reconstruct all retained coefficient maps, rather than encoding them separately to accommodate fixed RGB input and output dimensions.
The shared latent grids and network parameters are jointly optimized under an HSI-domain rate-distortion objective, balancing full-spectrum reconstruction quality and bitrate.
Importantly, both interfaces achieve zero-shot HSI compression without requiring external HSI training data: \sys-HP directly reuses models pretrained on RGB images, while \sys-INR optimizes its neural representation independently for each input HSI.

We evaluate \sys on four natural-image datasets and four remote-sensing scenes against a range of RGB-based and HSI-specific compression methods.
Our comparisons cover both pretrained and per-image neural codecs, as well as conventional image and video codecs.
Both \sys-HP and \sys-INR achieve improved PSNR relative to competing baselines in their respective comparisons over common bitrate ranges.
Ablation studies demonstrate that PCA-based spectral reduction, when combined with RDO, improves compression performance and reduces sensitivity to the number of retained principal components.
Together, these experiments demonstrate the effectiveness of combining spectral dimensionality reduction with pretrained and per-image neural coding for zero-shot HSI compression. Our contributions are:

\begin{itemize}
    \item A zero-shot HSI compression framework that combines PCA-based spectral dimensionality reduction with pretrained and per-image neural coding interfaces.
    
    \item A joint HSI-domain RDO formulation for pretrained neural codecs, with an efficient coefficient-map-level coordinate descent scheme for adaptive coding option selection.
    
    \item An extensive evaluation on four natural-image datasets and four remote-sensing scenes against RGB-based and HSI-specific compression baselines, demonstrating the effectiveness of both coding interfaces and the complementary benefits of PCA-based spectral reduction and RDO.
\end{itemize}

%% file: sections/main_related_work.tex
\section{Related Work}

We review compression methods in three categories: conventional compression, pretrained neural compression, and per-image neural compression.
Within each category, we first discuss methods designed for HSIs, followed by general-purpose codecs developed for RGB images and videos that can be adapted to HSI compression.

\paragraph{Spectral representations and conventional coding.}

HSI-specific compression methods exploit spatial-spectral redundancy through predictive and transform-based techniques.
Predictive methods such as CCSDS-123~\cite{ccsds123b2} encode spatial-spectral residuals, while transform-based methods, such as wavelet/Tucker decompositions~\cite{karami2012tucker}, reduce redundancy through spectral and spatial transformations.
General-purpose image and video codecs provide coding techniques, including wavelet-based JPEG2000~\cite{jpeg2000part1} and VVC~\cite{bross2021vvc}, which combines prediction, transforms, and entropy coding.
Prior studies have also combined PCA-based spectral dimensionality reduction with these codecs, including JPEG2000~\cite{du2007hyperspectral} and video codecs~\cite{kwan2019new}.
While these studies establish the benefits of combining spectral reduction with conventional coding, our work extends this direction to pretrained and per-image neural codecs, with adaptations tailored to their coding mechanisms.

\paragraph{Pretrained neural compression.}

HSI-specific neural compression methods learn spatial-spectral representations from hyperspectral training data, including the compression models evaluated on HySpecNet-11k~\cite{fuchs2023hyspecnet} and the transformer-based autoencoder HyCoT~\cite{fuchs2024hycot}.
For general-purpose RGB image compression, end-to-end learned codecs jointly optimize analysis and synthesis transforms with entropy models~\cite{balle2017endtoend}.
Subsequent methods improve latent probability modeling through scale hyperpriors~\cite{balle2018hyperprior}, mean-scale hyperpriors and autoregressive context models~\cite{minnen2018joint}, and Gaussian mixture models with attention mechanisms~\cite{cheng2020learned}.
Learned video codecs exploit temporal dependencies, with SSF~\cite{agustsson2020ssf} using scale-space flow for motion compensation and DCVC-RT~\cite{jia2025dcvcrt} focusing on real-time video compression.
Unlike HSI-specific models that require hyperspectral training data, \sys-HP reuses frozen RGB-pretrained Hyperprior models and performs coefficient-map-level rate-distortion optimization to select coding options based on reconstructed-HSI distortion and bitrate.

\paragraph{Per-image neural compression.}
Untrained neural representations can be fitted to individual observations, as in Deep Image Prior~\cite{ulyanov2018dip}, Deep Decoder~\cite{heckel2019deepdecoder}, and snapshot compressive imaging~\cite{zhao2024unnsci}.
HSI-specific INR-based compression methods include sampling-based representations~\cite{rezasoltani2024hyperspectral}, HINER~\cite{shi2024hiner}, and HINER++~\cite{shi2025compression}, while CUINR~\cite{wang2026cuinr} incorporates spectral unmixing and NeRV-HSI~\cite{zhao2025nervhsi} adapts neural video representations to spectral bands.
Gaussian-splatting-based methods include LoR-SGS~\cite{li2025lorsgs}, which combines low-rank spectral representations with Gaussian primitives; LR-GS~\cite{zhang2026lrgs}, which models spectral continuity through low-rank representations; and GS-HSI~\cite{liu2025gshsi}, which incorporates cross-band priors into 2D Gaussian splatting.
For general-purpose RGB compression, COIN~\cite{dupont2021coin} represents images through quantized network parameters, while Cool-Chic~\cite{ladune2023coolchic,ladune2026coolchic5} and C3~\cite{c3_neural_compression} incorporate rate-distortion optimization into per-image neural coding.
Compared with HSI-specific INR methods, \sys-INR aims to reduce per-image optimization cost by encoding a compact set of PCA coefficient maps instead of the full spectral data.
Our method also provides an interface between HSIs and general-purpose INR codecs, leveraging their coding mechanisms to improve HSI compression.

%% file: sections/main_method.tex
\section{ZSHSI: Spectral Dimensionality Reduction for Neural Coding}
\label{sec:method}
\sys compresses hyperspectral image through two stages: spectral dimensionality reduction and neural spatial coding.
The first stage reduces spectral redundancy by representing the original spectral bands using a smaller number of components.
The second stage compresses these components through either pretrained neural coding, which reuses fixed neural codecs, or per-image neural coding, which optimizes a neural codec for each input image.
Both interfaces aim to optimize the trade-off between reconstruction distortion and transmission rate.

\subsection{Spectral dimensionality reduction}
\label{sec:spectral}
Let $X \in [0,1]^{H \times W \times B}$ denote a normalized hyperspectral image (HSI) with height $H$, width $W$, and $B$ spectral bands.
We reshape $X$ into $\mathbf{X} \in \mathbb{R}^{P \times B}$, where $P=HW$ and each row represents a pixel spectrum.
We apply principal component analysis (PCA) to retain $K \leq B$ principal components (PCs).
PCA computes the mean spectrum $\boldsymbol{\mu}\in\mathbb{R}^{B}$ and the spectral basis $\mathbf{U}_K\in\mathbb{R}^{B\times K}$, whose columns are the eigenvectors corresponding to the $K$ largest eigenvalues of the spectral covariance matrix.
The coefficient matrix $\mathbf{C}\in\mathbb{R}^{P\times K}$ is computed as
\begin{equation}
    \mathbf{C} =
    (\mathbf{X}-\mathbf{1}\boldsymbol{\mu}^{\top})\mathbf{U}_K.
\end{equation}
Each element $C_{pk}$ represents the projection coefficient of pixel $p$ onto the $k$-th PC.
Reshaping the $k$-th column of $\mathbf{C}$ into an $H\times W$ image yields a \textit{coefficient map}.

Before neural coding, each coefficient map is normalized to $[0,1]$ using its minimum value $\ell_k$ and normalization span $s_k>0$, defined as the difference between its maximum and minimum values.
The normalized maps form a tensor $Z\in[0,1]^{H\times W\times K}$.
After decoding, the coefficients are recovered as $\hat C_{pk}=\ell_k+s_k\hat Z_{pk}$, where $\hat Z_{pk}$ denotes the decoded normalized coefficient of pixel $p$ for the $k$-th PC.

The original spectral bands are reconstructed from $\hat{\mathbf{C}}$, $\tilde{\boldsymbol{\mu}}$, and $\tilde{\mathbf{U}}_K$, where $\hat{\mathbf{C}}$ is recovered through neural decoding, while $\tilde{\boldsymbol{\mu}}$ and $\tilde{\mathbf{U}}_K$ are obtained from separately transmitted spectral information:
\begin{equation}
    \hat{\mathbf{X}} =
    \operatorname{clip}_{[0,1]}
    \left(
    \mathbf{1}\tilde{\boldsymbol{\mu}}^\top
    + \hat{\mathbf{C}}\tilde{\mathbf{U}}_K^\top
    \right).
    \label{eq:spectral_reconstruction}
\end{equation}
Finally, $\hat{\mathbf{X}}$ is reshaped into
the reconstructed HSI $\hat{X}\in[0,1]^{H\times W\times B}$.

\subsection{Pretrained neural coding}
\label{sec:pretrain}

\paragraph{Hyperprior and Adaptation.}
Our pretrained neural coding interface, \sys-HP, builds on Hyperprior~\cite{balle2018hyperprior,minnen2018joint,cheng2020learned}, a neural image codec trained on RGB image datasets to learn a generalizable transform between images and compressed latent representations.
\sys-HP reuses pretrained Hyperprior models with fixed network parameters, without training on HSI data.
Since Hyperprior operates on three-channel RGB images, we adapt it to PCA coefficient maps by repeating each normalized map three times to form a three-channel input.
Although grouping three distinct coefficient maps reduces the number of codec invocations, their weak inter-channel correlation can increase the coding rate.
In contrast, repeating the same map creates highly correlated channels that can be compressed more efficiently.
Our experiments in Appendix~\ref{supp:channel} confirm that channel repetition achieves better rate-distortion performance than grouping distinct coefficient maps.

\paragraph{HSI-domain Rate-Distortion Optimization (RDO).}

\input{sections/main_algorithm_pca_rd}

Hyperprior provides multiple pretrained models with different rate-distortion characteristics, allowing \sys-HP to optimize compression performance through model selection without training.
We formulate an HSI-domain RDO problem to jointly select coding options across coefficient maps based on reconstructed-HSI distortion and transmission bitrate.
We consider two pretrained Hyperprior architectures: mean-scale and autoregressive~\cite{minnen2018joint}, each with multiple quality levels.
The available coding options form a set $\mathcal{Q}$, including mean-scale models at quality levels 1 and 8, autoregressive models at levels 1, 3, 6, and 8, and a skip option.
For the coefficient matrix $\mathbf{C} = [\mathbf{c}_1,\ldots,\mathbf{c}_K]$,
we define a coding option vector:
\begin{equation}
    \mathbf{q}(\mathbf{C}) =
    [q(\mathbf{c}_1),\ldots,q(\mathbf{c}_K)]
    \in \mathcal{Q}^{K},
    \quad q(\mathbf{c}_k)\in\mathcal{Q},
\end{equation}
where $q(\mathbf{c}_k)$ specifies the coding option
assigned to the $k$-th coefficient map.
The skip option transmits no map payload and sets the reconstructed coefficients $\hat{\mathbf{C}}_{:k}=0$.
For each non-skip option, we encode and decode the corresponding coefficient map using the selected pretrained model, caching its reconstruction, bitstream, and bitrate.

We optimize the coding option vector by minimizing the following HSI-domain rate-distortion objective:
\begin{equation}
    \min_{\mathbf{q}(\mathbf{C}) \in \mathcal{Q}^{K}}
    J_{\alpha}(\mathbf{q}(\mathbf{C}); X)
    =
    D(X,\hat{X}_{\mathbf{q}(\mathbf{C})})
    + \alpha R(\mathbf{q}(\mathbf{C})),
\end{equation}
where $\hat{X}_{\mathbf{q}(\mathbf{C})}$ is the reconstructed HSI obtained from the decoded coefficient matrix $\hat{\mathbf{C}}_{\mathbf{q}(\mathbf{C})}$ using Eq.~(2).
The distortion term $D$ is defined as the negative mean per-band PSNR between the original and reconstructed HSI.
The rate term $R$ denotes the complete transmitted bitrate in bits per pixel per channel (bpppc), and $\alpha$ controls the trade-off between reconstruction distortion and bitrate.

Exhaustively evaluating all $|\mathcal{Q}|^K$ combinations of coding options across $K$ coefficient maps is computationally infeasible.
We therefore employ coordinate descent to iteratively optimize one coding decision while keeping the others fixed.
Specifically, for each coefficient map $\mathbf{c}_k$, we evaluate $J_\alpha$ for every candidate option $q(\mathbf{c}_k)\in\mathcal{Q}$, while keeping the coding options for the remaining maps unchanged.
We then update $q(\mathbf{c}_k)$ to the option that minimizes the objective.
A complete pass through all $K$ coefficient maps constitutes one coordinate sweep.
We perform up to eight sweeps, terminating early if no coding decisions change over a complete sweep.
To reduce the computational cost, we evaluate reconstructed-HSI distortion on a spatial grid sampled every four pixels along both spatial dimensions, rather than using all pixels.
Initialization and warm-start strategies are described in Appendix~\ref{supp:rdo}.

\subsection{Per-image neural coding}
\label{sec:inr}

\paragraph{Implicit Neural Codec.}
Cool-Chic~\cite{ladune2023coolchic, ladune2026coolchic5} is an implicit neural image codec designed for three-channel RGB images that learns a compact representation for each input image.
It represents image content using multiscale latent grids, reconstructs pixel values through a lightweight synthesis network, and employs a probability model for entropy coding of quantized latent values.
During encoding, the latent grids and network parameters are jointly optimized under a rate-distortion objective that balances reconstruction distortion and bitrate.
The optimized latent grids and network parameters are then quantized and encoded into a bitstream, from which the decoder reconstructs the image.

\paragraph{Joint Coefficient Map Coding.}
We design an implicit neural coding interface, \sys-INR, that adapts Cool-Chic to jointly encode all $K$ PCA coefficient maps.
We modify the synthesis network output dimension from three to $K$, while retaining Cool-Chic's multiscale latent grids, upsampling operations, and probability model.
By using a single Cool-Chic model with shared latent grids and network parameters, \sys-INR can exploit dependencies across coefficient maps while reducing the parameter transmission overhead of using separate models.
We jointly optimize the latent grids $\mathbf{y}$, synthesis network parameters $\boldsymbol{\theta}$, and probability model parameters $\boldsymbol{\phi}$ using the following objective:
\begin{equation}
\min_{\mathbf{y},\boldsymbol{\theta},\boldsymbol{\phi}}
    \frac{\|X-\hat{X}(\mathbf{y},\boldsymbol{\theta})\|_F^2}{HWB}
    + \lambda R(\mathbf{y},\boldsymbol{\theta},\boldsymbol{\phi}),
    \label{eq:inr_rdo}
\end{equation}
where $\hat{X}$ is reconstructed from the decoded coefficient maps using Eq.~\eqref{eq:spectral_reconstruction}, $R$ denotes the estimated bitrate of the latent grids and network parameters in bpppc, and $\lambda$ controls the rate-distortion trade-off.
The HSI-domain loss accounts for each coefficient map's normalization scale and its contribution to spectral reconstruction. Equal errors in normalized maps can therefore produce different errors in the reconstructed HSI.

\subsection{Bitrate Calculation}
\label{sec:rate}
We calculate the bitrate of both coding interfaces by accounting for all information required for decoding:
\begin{equation}
    R = \frac{1}{HWB}(L_{\mathrm{meta}} + L_{\mathrm{PCA}}
    + L_{\mathrm{codec}}),
    \label{eq:bitrate}
\end{equation}
where $L_{\mathrm{meta}}$ denotes metadata overhead, and $L_{\mathrm{PCA}}$ includes the spectral mean, PCA basis, and coefficient normalization parameters.
For \sys-HP, $L_{\mathrm{codec}}$ includes the coding option selected for each coefficient map and the bitstreams produced by the pretrained models.
For \sys-INR, $L_{\mathrm{codec}}$ includes the encoded latent grids and network parameters, including those of the synthesis network and probability model.
All terms in the numerator are measured in bits, and $R$ is expressed in bits per pixel per channel (bpppc).
For both coding interfaces, the spectral mean and PCA basis are quantized to 16-bit floating-point precision and transmitted as side information.
The encoder uses these quantized parameters to ensure consistency with the decoder when reconstructing all spectral bands.

%% file: sections/main_algorithm_pca_rd.tex
\begin{algorithm}[t]
\caption{HSI-domain Rate-Distortion Optimization}
\label{alg:rdo}
\begin{algorithmic}[1]

\Require HSI $X$, coefficient matrix
$\mathbf{C}=[\mathbf{c}_1,\ldots,\mathbf{c}_K]$,
coding options $\mathcal{Q}$, maximum sweeps $T$,
RD weights $\mathcal{A}$
\Ensure Optimized coding option vectors
$\mathbf{q}_{\alpha}^{*}(\mathbf{C})$ for each $\alpha\in\mathcal{A}$
\For{$\alpha \in \mathcal{A}$}
    \State $\mathbf{q}(\mathbf{C}) \gets \operatorname{Initialize}(\alpha)$
    \For{$s = 1,\ldots,T$}
        \State $\mathbf{q}_{\mathrm{old}} \gets \mathbf{q}(\mathbf{C})$
        \For{$k = 1,\ldots,K$}
            \Comment{Coordinate sweeps}
            \For{$q_{\mathrm{cand}} \in \mathcal{Q}$}
                \Comment{Testing each option}
                \State $\mathbf{q}' \gets
                \mathbf{q}(\mathbf{C})_{k\leftarrow q_{\mathrm{cand}}}$
                \Comment{Replace option $k$}
                \State $J(q_{\mathrm{cand}}) \gets
                J_\alpha(\mathbf{q}';X)$
                \Comment{Sampled HSI}
            \EndFor
            \State $q(\mathbf{c}_k) \gets
            \arg\min_{q_{\mathrm{cand}}\in\mathcal{Q}}
            J(q_{\mathrm{cand}})$
        \EndFor
        \If{$\mathbf{q}(\mathbf{C}) = \mathbf{q}_{\mathrm{old}}$}
            \State \textbf{break}
            \Comment{Early termination}
        \EndIf
    \EndFor
    \State $\mathbf{q}_{\alpha}^{*}(\mathbf{C})
    \gets \mathbf{q}(\mathbf{C})$
\EndFor
\end{algorithmic}
\end{algorithm}

%% file: sections/main_experiments.tex
\section{Experiments}
\label{sec:experiments}
We evaluate the compression performance of both coding interfaces, \sys-HP and \sys-INR, on natural and remote sensing HSIs.
We further conduct ablation studies to examine the contributions of PCA-based spectral dimensionality reduction and rate-distortion optimization (RDO).

\subsection{Datasets, baselines, and metrics}

\begin{table}[!htbp]
\centering
\caption{Summary of the HSI datasets used in our evaluation.}
\label{tab:datasets}
\small
\begin{tabular}{lcc|lcc}
\toprule
\multicolumn{3}{c|}{\textbf{Natural HSIs}} &
\multicolumn{3}{c}{\textbf{Remote Sensing HSIs}} \\
\cmidrule(lr){1-3}\cmidrule(lr){4-6}
Dataset & Bands & Images &
Dataset & Bands & Images \\
\midrule
CAVE   & 31  & 32 & Indian Pines     & 200 & 1 \\
FVGNET & 204 & 100 & Jasper Ridge     & 198 & 1 \\
KAUST  & 34  & 409  & Pavia University & 103 & 1 \\
ICVL   & 31  & 201  & Cuprite          & 188 & 1 \\
\midrule
\textbf{Total} & -- & \textbf{742} &
\textbf{Total} & -- & \textbf{4} \\
\bottomrule
\end{tabular}
\end{table}

\paragraph{Data.}
We evaluate our methods  on eight HSI benchmark datasets, comprising four natural HSI datasets, CAVE~\cite{yasuma2010cave}, FVGNET~\cite{makarenko2022fvgnet}, KAUST~\cite{kaust_dataset}, and ICVL~\cite{arad2016sparse}, and four remote sensing datasets, Indian Pines, Jasper Ridge, Pavia University, and Cuprite.
Table~\ref{tab:datasets} summarizes the number of images and spectral bands in each dataset.
We evaluate \sys-HP on all images across the eight datasets.
Since \sys-INR and the per-image optimization baselines require more than 4,000 optimization steps per image, we evaluate them on a subset of images from the natural HSI datasets and all images from the remote sensing datasets.

\paragraph{Baselines and Metrics.}
For \sys-HP, we compare against Hyperprior-based image codecs~\cite{balle2018hyperprior,minnen2018joint,cheng2020learned}, the conventional video codec VVC~\cite{bross2021vvc}, and two learned video codecs, SSF~\cite{agustsson2020ssf} and DCVC-RT~\cite{jia2025dcvcrt}.
For \sys-INR, the baselines include Cool-Chic~\cite{ladune2026coolchic5}, two INR-based HSI compression methods, HINER~\cite{shi2024hiner} and HINER++~\cite{shi2025compression}, and three Gaussian-splatting-based HSI compression methods, LoR-SGS~\cite{li2025lorsgs}, LR-GS~\cite{zhang2026lrgs}, and GS-HSI~\cite{liu2025gshsi}.
These methods optimize their representations for each input image during encoding.
For codecs designed for RGB inputs, we group consecutive HSI bands into three-channel inputs and compress each group independently.
We measure compression rate in bits per pixel per channel (bpppc) and evaluate reconstruction quality using mean per-band PSNR.

\subsection{Rate-distortion performance of ZSHSI-HP}

\begin{figure}[!htbp]
    \centering
    \includegraphics[width=\linewidth]{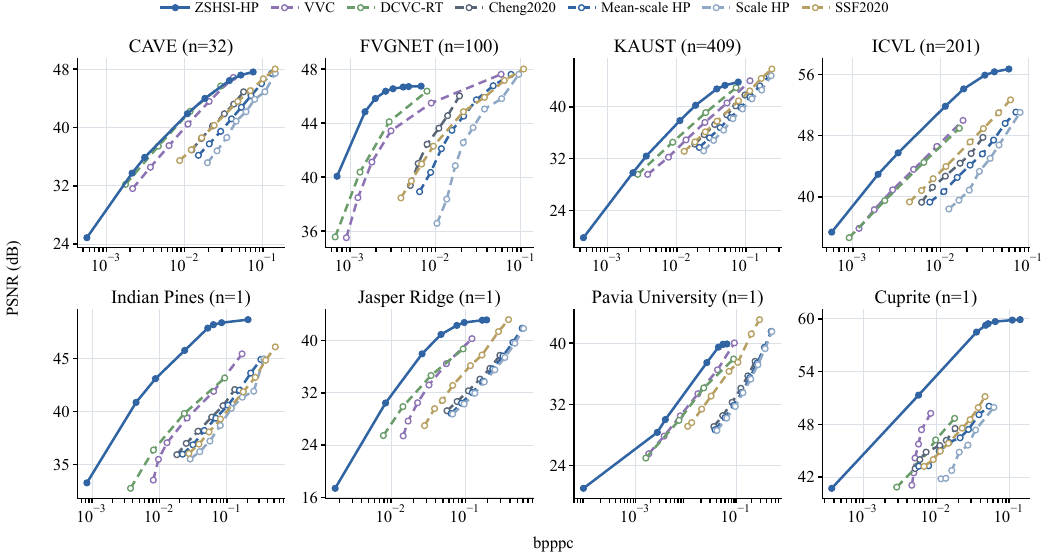}
    \caption{PSNR-rate comparison of ZSHSI-HP and baselines across eight HSI datasets. Baselines include VVC~\cite{bross2021vvc}, DCVC-RT~\cite{jia2025dcvcrt}, Cheng2020~\cite{cheng2020learned}, mean-scale Hyperprior (Mean-scale HP)~\cite{minnen2018joint}, scale Hyperprior (Scale HP)~\cite{balle2018hyperprior}, and SSF2020~\cite{agustsson2020ssf}.}
    \label{fig:ZSHSI-HP_PSNR}
\end{figure}

Fig.~\ref{fig:ZSHSI-HP_PSNR} compares the PSNR-rate performance of \sys-HP with pretrained image and video codecs across eight HSI datasets.
Using at most $K=12$ coefficient maps, \sys-HP generally achieves higher PSNR than directly applied pretrained image codecs within overlapping bitrate ranges.
Compared with VVC and DCVC-RT, the gains are particularly pronounced on ICVL, Indian Pines, and Cuprite, while on CAVE, \sys-HP provides a moderate gain over VVC and performs close to DCVC-RT.
\sys-HP also provides gains over these video codecs on FVGNET, KAUST, Jasper Ridge, and Pavia University, although their magnitude varies with bitrate.
These results demonstrate the effectiveness of combining PCA-based spectral dimensionality reduction with HSI-domain coding-option selection to adapt pretrained image codecs to HSI compression without updating network weights.
Detailed quantitative PSNR results for each dataset and compression time measurements are provided in Appendix~\ref{supp:hp}.

\subsection{Rate-distortion performance of ZSHSI-INR}

\begin{figure}[!htbp]
    \centering
    \includegraphics[width=\linewidth]{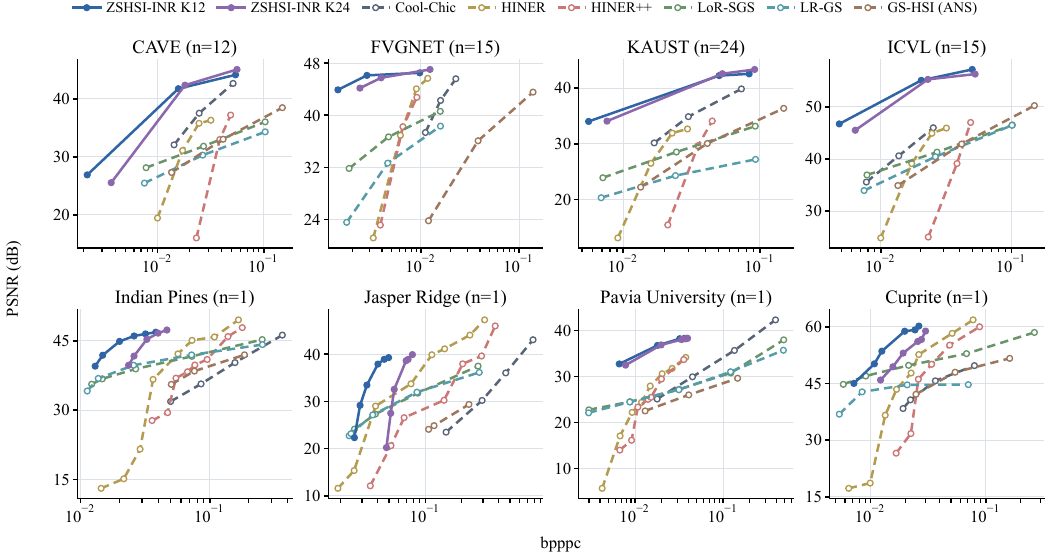}
    \caption{PSNR-rate comparison of ZSHSI-INR K12/K24 and baselines across eight HSI datasets. Baselines include Cool-Chic~\cite{ladune2026coolchic5}, HINER~\cite{shi2024hiner}, HINER++~\cite{shi2025compression}, LoR-SGS~\cite{li2025lorsgs}, LR-GS~\cite{zhang2026lrgs}, and GS-HSI~\cite{liu2025gshsi}.}
    \label{fig:ZSHSI-INR_PSNR}
\end{figure}

Fig.~\ref{fig:ZSHSI-INR_PSNR} compares \sys-INR against INR-based and Gaussian-splatting-based HSI compression methods.
K12 and K24 denote \sys-INR with $K=12$ and $K=24$ retained principal components, respectively.
Within overlapping bitrate ranges, \sys-INR achieves higher PSNR than Cool-Chic, with particularly large gains on ICVL, Pavia University, and Cuprite.
It also generally outperforms Gaussian-splatting-based methods, except at low bitrates on Jasper Ridge, where LoR-SGS and LR-GS achieve higher PSNR, and on Cuprite, where LoR-SGS performs better.
To obtain bitrate ranges overlapping with \sys-INR, we adjust the network widths and quantization settings of HINER and HINER++ rather than using their default configurations.
Within these ranges, \sys-INR generally achieves higher PSNR, although HINER outperforms K24 at low bitrates on Jasper Ridge.
Finally, K12 and K24 exhibit different rate-distortion trade-offs across the datasets, with K12 performing particularly well on Jasper Ridge and Cuprite.
This suggests that retaining more principal components does not necessarily improve reconstruction quality and may increase bitrate.
Detailed quantitative PSNR results for each dataset and compression time measurements are provided in Appendix~\ref{supp:inr}.

\begin{figure}[!htbp]
    \centering
    \includegraphics[width=\linewidth]{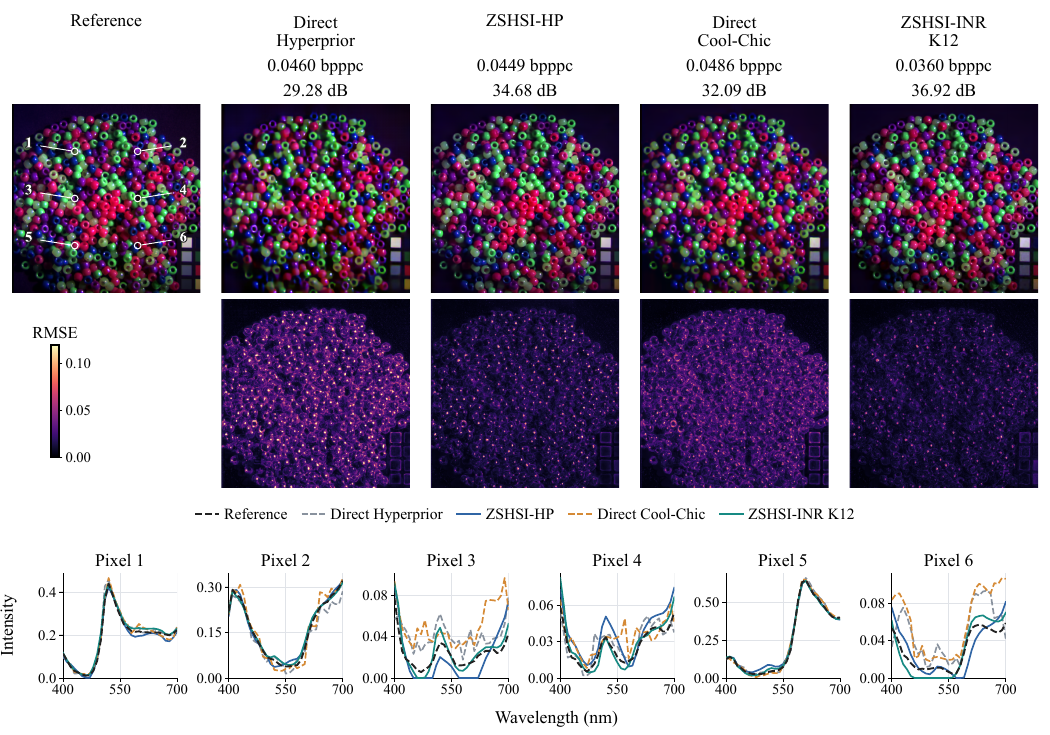}
    \caption{
Spatial and spectral reconstruction of the CAVE \textit{beads} image.
Top: reference and reconstructed pseudo-RGB images.
Middle: per-pixel RMSE across all spectral bands (darker is better).
Bottom: spectra at the six marked pixels, matching the locations in Fig.~\ref{fig:motivation}.
}
    \label{fig:reconstruction-visualization}
\end{figure}

For qualitative comparison, Fig.~\ref{fig:reconstruction-visualization} presents reconstructed images from \sys-HP, \sys-INR (K12), and their corresponding baselines, mean-scale Hyperprior and Cool-Chic, on a CAVE image.
For each method, we select the measured operating point with the highest PSNR under a common bitrate limit of $0.04865$ bpppc.
The actual bitrates are reported in the figure.
Figure~\ref{fig:reconstruction-visualization} also compares the reference and reconstructed spectra at six marked pixel locations, matching those in Fig.~\ref{fig:motivation}.

\FloatBarrier
\input{sections/main_ablation_studies}

%% file: sections/main_ablation_studies.tex
\subsection{Ablation Studies}
\label{sec:analysis}

We conduct two ablation studies to investigate the role of RDO in \sys-HP.
The first examines how PCA and allocation flexibility affect compression performance, while the second evaluates the impact of RDO on selecting the number of retained principal components $K$.

\begin{figure}[!htbp]
\centering
\includegraphics[width=\linewidth]{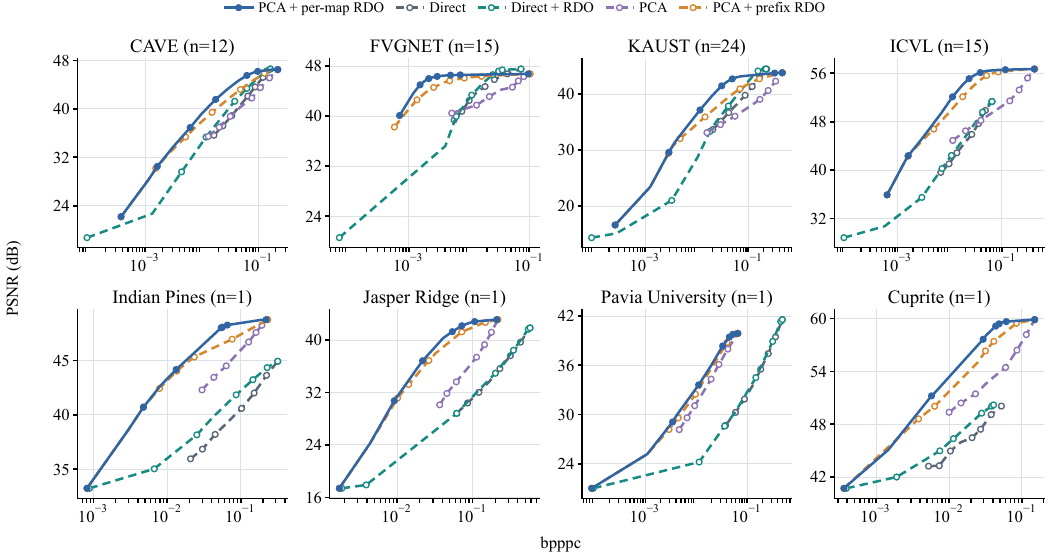}
\caption{
\textbf{Effect of Progressive RDO Strategies.}
PSNR-rate comparison of five configurations across eight datasets, progressively introducing RDO strategies to improve PCA-based compression.
}
\label{fig:rdo-flexibility}
\end{figure}

\paragraph{Exploring RDO strategies.}
We investigate different RDO strategies to identify an effective coding scheme for PCA-based HSI compression.
Fig.~\ref{fig:rdo-flexibility} compares five configurations across eight datasets, using the same pretrained mean-scale Hyperprior models at eight quality levels.
We begin with two configurations without RDO: \textit{Direct} compresses consecutive spectral bands as three-channel inputs, while \textit{PCA} compresses the first $K=12$ coefficient maps, both using a shared quality level.
We first introduce \textit{PCA + prefix RDO}, which optimizes the number of retained PCs and a shared quality level.
We then extend it to \textit{PCA + per-map RDO}, which independently selects a quality level or skips each coefficient map, as described in Sec.~\ref{sec:pretrain}.
To assess whether RDO alone provides similar benefits, we also evaluate \textit{Direct + RDO}, which applies independent quality selection and skipping to each three-band group without PCA.
All RDO configurations optimize the same HSI-domain rate-distortion objective.

As shown in Fig.~\ref{fig:rdo-flexibility}, we first observe that PCA alone does not consistently outperform direct coding, particularly on CAVE, FVGNET, and KAUST.
This motivates introducing RDO to better allocate bits across the retained PCs.
We find that prefix RDO improves PCA-based compression by adaptively selecting the number of retained coefficient maps.
However, restricting all retained maps to a shared quality level limits the allocation of bits across PCs.
By removing this restriction, per-map RDO achieves further improvements, particularly at intermediate bitrates on KAUST and Cuprite, although the two strategies tend to converge at higher bitrates.
Moreover, PCA-based RDO generally outperforms Direct + RDO, indicating that adaptive coding benefits from PCA-based spectral reduction.
These findings motivate our final per-map RDO design, which provides the best overall rate-distortion performance among the evaluated strategies.
We further evaluate PSNR-only RDO with VVC, AV1, and JPEG2000 in Appendix~\ref{supp:rdo-classical}.

\begin{figure}[!htbp]
\centering
\includegraphics[width=\linewidth]{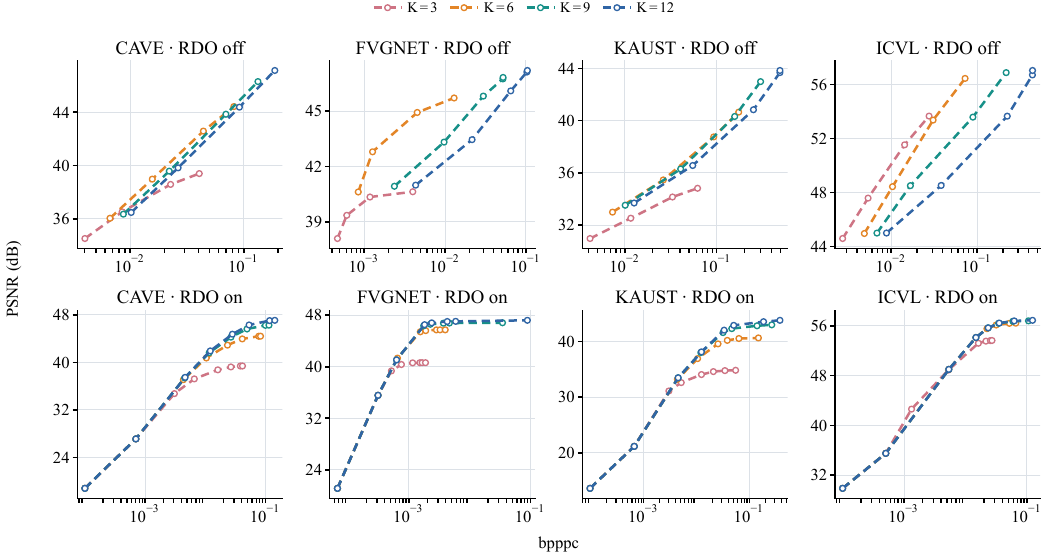}
\caption{\textbf{Effect of RDO on the selection of retained principal components.}
The first row shows results without RDO, where all $K$ coefficient maps are encoded using a shared coding option.
The second row shows results with RDO, where $K$ specifies the maximum number of coefficient maps, each of which can be assigned a different coding option or skipped.}
\label{fig:rank-control}
\end{figure}

\paragraph{Effect of RDO on the choice of $K$.}
We evaluate $K=3, 6, 9, 12$ to investigate how RDO affects the choice of the number of retained principal components.
Figure~\ref{fig:rank-control} compares these configurations using the same six Hyperprior coding options.
Without RDO, all $K$ coefficient maps are encoded using a shared coding option.
With RDO, $K$ defines the maximum number of coefficient maps available for coding, allowing each map to use a different coding option or be skipped.

As shown in the first row of Fig.~\ref{fig:rank-control}, without RDO, smaller values of $K$ can achieve better rate-distortion performance at low bitrates, while larger values provide higher reconstruction quality at high bitrates.
This makes the choice of $K$ dependent on the target bitrate.
In contrast, the second row shows that RDO reduces sensitivity to $K$ at low bitrates by allowing coefficient maps to be skipped, while larger values of $K$ still provide opportunities to improve reconstruction quality at higher bitrates.
These results indicate that RDO reduces sensitivity to the choice of $K$ and improves rate-distortion performance across a broader bitrate range through adaptive coefficient map selection and coding.

%% file: sections/main_conclusion.tex
\section{Conclusion}
\label{sec:conlusion}
In this paper, we presented \sys, a zero-shot HSI compression framework that combines PCA-based spectral dimensionality reduction with pretrained and per-image neural codecs.
By transforming spectral bands into a compact set of spatial coefficient maps, \sys enables existing neural codecs to exploit spectral redundancy without requiring external HSI training data.
For pretrained coding, we introduced coefficient-map-level rate-distortion optimization to adaptively select coding options while preserving the pretrained models.
For per-image coding, we adapted the neural representation to jointly encode coefficient maps using shared latent grids and network parameters.
Experiments across natural and remote sensing HSI datasets demonstrated improvements over existing compression baselines.
Ablation studies further showed that combining PCA-based spectral reduction with RDO improves compression performance and reduces sensitivity to the number of retained principal components.
These findings highlight the potential of adapting existing neural codecs to HSI compression through spectral dimensionality reduction and codec-specific optimization.

%% file: sections/supp_channel.tex
\section{Channel Adaptation for Pretrained Coding}
\label{supp:channel}
\subsection{Comparison Protocol}
We compare two strategies for adapting PCA coefficient maps ($K$=12) to pretrained Hyperprior codecs~\cite{minnen2018joint}.
\textit{Repetition} replicates each normalized coefficient map across three input channels, producing 12 three-channel inputs, and retains the first decoded channel for each map.
\textit{Grouping} combines three consecutive coefficient maps into a single three-channel input, producing four inputs, and retains all three decoded channels.

We evaluate both mean-scale and autoregressive Hyperprior models using all eight pretrained quality levels, with RDO disabled.
For both strategies, we reconstruct the full HSI evaluate reconstruction quality using mean per-band PSNR.
The bitrate is calculated as the total number of transmitted bits divided by $HWB$, accounting for spectral information, metadata, and encoded coefficient-map bitstreams.

\subsection{Comparison Results}
\begin{figure}[!htbp]
    \centering
    \includegraphics[width=\linewidth]{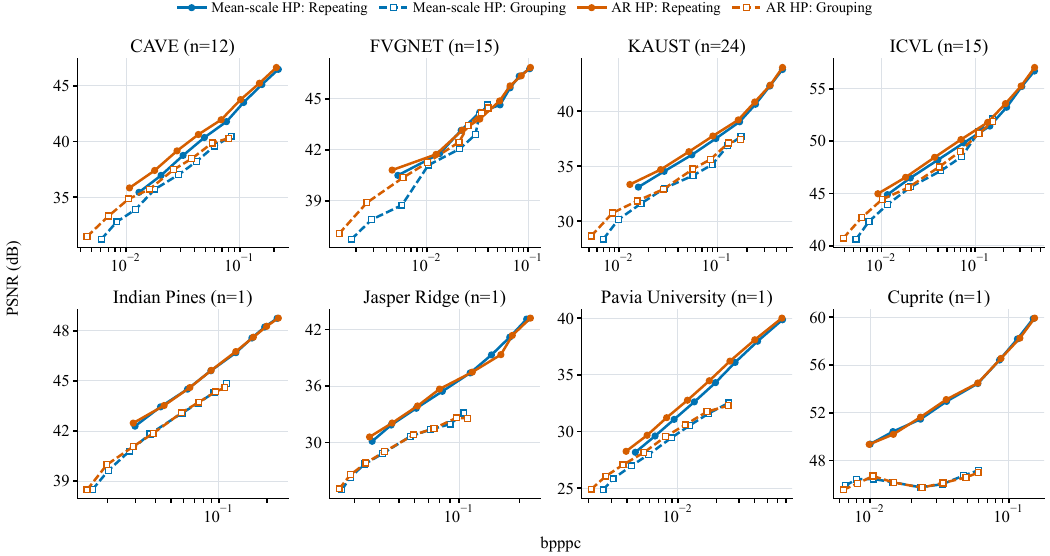}
    \caption{Channel-strategy comparison for pretrained mean-scale Hyperprior (blue) and autoregressive Hyperprior (orange).
    Repeating replicates each coefficient map into three identical channels while grouping combines three distinct maps together.}
    \label{fig:supp-channel-combined}
\end{figure}

Figure~\ref{fig:supp-channel-combined} compares the rate-distortion performance of repetition and grouping using mean-scale and autoregressive Hyperprior codecs.
For each quality level, we average the bitrate and PSNR across images within each dataset.
To quantify the gains, we linearly interpolate PSNR over log-bitrate and average the differences within the overlapping bitrate range.
As reported in Table~\ref{tab:supp-channel-gains}, repetition consistently outperforms grouping across all eight datasets for both codecs.
For mean-scale Hyperprior, repetition achieves average PSNR gains ranging from $0.79$ to $5.60$~dB, with a mean gain of $2.03$~dB averaged equally across datasets.
Similarly, autoregressive Hyperprior achieves gains ranging from $0.30$ to $5.62$~dB, with an overall mean gain of $2.09$~dB.
These results demonstrate that channel repetition provides better rate-distortion performance than grouping across both pretrained Hyperprior architectures, supporting its use in \sys-HP.

\begin{table}[!htbp]
    \centering
    \caption{Average PSNR gains (dB) of repetition over grouping for two pretrained Hyperprior codecs. For each codec and dataset, gains are averaged over the common measured log-bitrate interval.}
    \label{tab:supp-channel-gains}
    \small
    \setlength{\tabcolsep}{4pt}
    \begin{tabular}{@{}lrr@{}}
        \toprule
        Dataset & \shortstack{Mean-scale HP\\$\Delta$PSNR (dB)} & \shortstack{Autoregressive HP\\$\Delta$PSNR (dB)} \\
        \midrule
        CAVE & $+1.31$ & $+1.51$ \\
        FVGNET & $+0.81$ & $+0.30$ \\
        KAUST & $+1.73$ & $+1.84$ \\
        ICVL & $+0.79$ & $+0.96$ \\
        Indian Pines & $+1.28$ & $+1.31$ \\
        Jasper Ridge & $+2.99$ & $+3.23$ \\
        Pavia University & $+1.72$ & $+1.99$ \\
        Cuprite & $+5.60$ & $+5.62$ \\
        \bottomrule
    \end{tabular}
\end{table}

%% file: sections/supp_rdo.tex
\section{RDO Initialization and Additional Codec Experiments}
\label{supp:rdo}

\subsection{RDO Initialization and Warm Starts}
\label{supp:rdo-initialization}
For each image, we construct a deterministic pool of initial allocations from three sources: (i) an all-skip allocation, (ii) shared-option prefixes of lengths $3,6,9,12$, each using one of the six non-skip coding options for the retained maps, and (iii) 13 allocations generated using a coefficient-domain MSE surrogate.

For the third group, let $\widehat{\mathbf c}_k(q_k)$ denote the decoded coefficients of the $k$-th map under coding option $q_k$, where $\widehat{\mathbf c}_k(0)=0$ represents skipping the map.
We define the surrogate objective as
\begin{equation}
\begin{aligned}
    &R(\mathbf q)+\eta\,255^2 E_c(\mathbf q),\\
    &E_c(\mathbf q)=\frac{1}{HWB}\sum_{k=1}^{K}
    \|\mathbf c_k-\widehat{\mathbf c}_k(q_k)\|_2^2,
\end{aligned}
\end{equation}
where $\eta\in\{0.001\cdot2^j:j=0,\ldots,9\}\cup\{1,2,4\}$ controls the rate-distortion trade-off.

For each $\eta$, we enumerate the highest non-skipped component index $r\in\{0,\ldots,K\}$, where $r=0$ represents the all-skip allocation.
For each $r>0$, we independently select coding options for the first $r$ maps to minimize their surrogate contributions, requiring map $r$ to be encoded and skipping all subsequent maps.
The comparison across values of $r$ accounts for the required spectral information and signaling overhead.
Coefficient-domain errors are computed using all spatial samples.
We retain the allocation with the lowest surrogate objective for each $\eta$ and remove duplicates from the combined pool, yielding at most 38 initial candidates.

For each RDO weight $\alpha$, we evaluate all allocations in the initial candidate pool using the HSI-domain objective $J_\alpha=-\mathrm{PSNR}+\alpha R$ and select the allocation with the lowest objective value to initialize coordinate descent.
Starting from the second weight, we also include the optimized allocation from the preceding weight as a warm-start candidate and evaluate it under the current $\alpha$.
Only the best-scoring allocation is selected for initialization, rather than running coordinate descent from every candidate.

\subsection{Ablation Study Details}
\label{supp:rdo-strategies}
Without RDO, \textit{Direct} encodes consecutive triplets of original spectral bands, while \textit{PCA} encodes all 12 coefficient maps using channel repetition.
Both configurations use a shared quality level across all inputs and are evaluated at all eight quality levels without skipping.
\textit{PCA + prefix RDO} exhaustively evaluates the all-skip allocation and all combinations of prefix length $r\in\{1,\ldots,12\}$ and shared quality level $q\in\{1,\ldots,8\}$.
For each RDO weight $\alpha$, it selects the allocation with the lowest objective value among the resulting $1+12\times8=97$ configurations.
None of these three methods requires coordinate descent or warm starts.
\textit{Direct + RDO} operates on $N=\lceil B/3\rceil$ consecutive three-band groups.
Its initial candidate pool consists of the all-skip allocation and all shared-quality prefixes of lengths $1,\ldots,N$, yielding $1+8N$ candidates before adding the warm-start allocation from the preceding RDO weight.

\begin{figure}[!htbp]
    \centering
    \includegraphics[width=\linewidth]{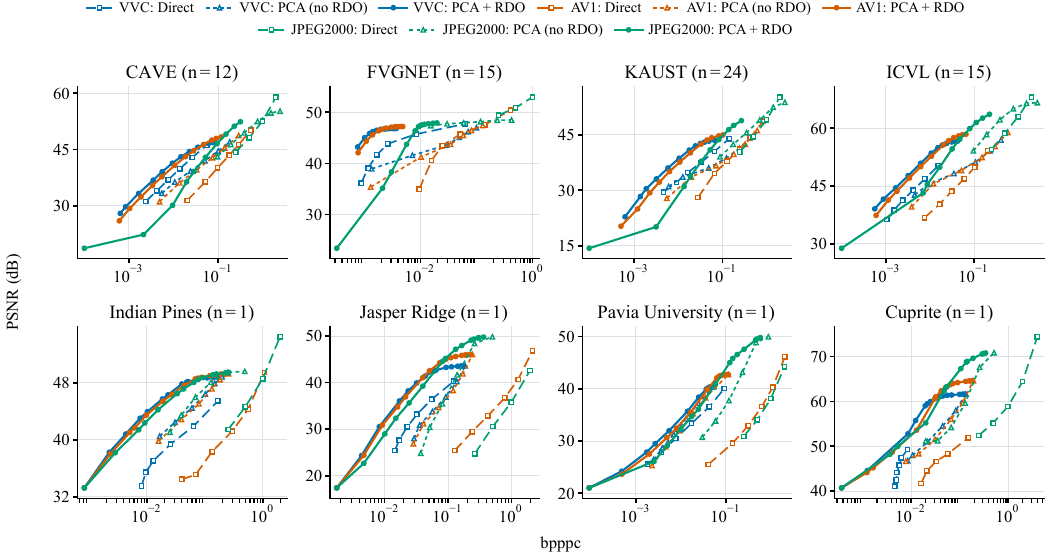}
    \caption{
    \textbf{Effect of PCA and RDO on Classical Codecs.}
    Each panel compares nine rate-distortion curves: Direct, PCA, and PCA + RDO for VVC (blue), AV1 (orange), and JPEG2000 (green).
    For readability, Direct JPEG2000 points exceeding the maximum PSNR of the other eight curves in the same panel by more than 5~dB are omitted from the visualization.}
    \label{fig:supp-classical-rdo}
\end{figure}
\input{tables/supp_classical_rdo_gains}

\subsection{RDO with Classical Codecs}
\label{supp:rdo-classical}
We evaluate the effectiveness of PCA-based RDO with three classical codecs: VVC~\cite{bross2021vvc}, AV1~\cite{han2021av1}, and JPEG2000~\cite{taubman2002jpeg2000}.
For each codec, we compare three configurations: \textit{Direct}, \textit{PCA}, and \textit{PCA + RDO}.
Both PCA-based configurations retain $K=12$ coefficient maps.
\textit{PCA} encodes all 12 maps at a shared quality level without skipping, while \textit{PCA + RDO} independently selects a quality level or skip option for each map.
The available quality levels correspond to different rate-distortion trade-offs supported by each codec.
Coefficient maps are encoded independently using VTM~\cite{source_vtm} all-intra with QPs $\{47,42,37,32,27,22\}$, libaom AV1~\cite{source_libaom} with CRFs $\{60,50,40,30,20,10\}$, or irreversible OpenJPEG~\cite{source_openjpeg} through Pillow~\cite{source_pillow_jpeg2000} with compression ratios $\{64,32,16,8,4,2\}$.

Figure~\ref{fig:supp-classical-rdo} demonstrates the benefits of PCA-based RDO, particularly at low bitrates.
To quantify these improvements, we linearly interpolate PSNR over log-bitrate and compute the average PSNR differences over the common bitrate interval of all three configurations for each codec and dataset.
Table~\ref{tab:supp-classical-rdo-gains} reports the resulting gains and corresponding bpppc intervals.
Across all intervals, \textit{PCA + RDO} consistently outperforms both \textit{Direct} and \textit{PCA}.
Compared with \textit{PCA}, the average PSNR gains range from $1.42$ to $7.98$~dB for VVC, $1.14$ to $8.66$~dB for AV1, and $0.01$ to $4.52$~dB for JPEG2000.
Compared with \textit{Direct}, the corresponding gains range from $2.46$ to $6.25$~dB, $10.04$ to $18.61$~dB, and $6.95$ to $23.47$~dB, respectively.
No common bitrate interval exists for VVC on Cuprite, AV1 on FVGNET, or JPEG2000 on FVGNET and ICVL, thereby no average gains reporting for these cases.
At higher bitrates, however, \textit{Direct} JPEG2000 can achieve higher PSNR, as the reconstruction quality of the fixed-$K$ \textit{PCA + RDO} saturates.

%% file: tables/supp_classical_rdo_gains.tex
\begin{table}[!htbp]
    \centering
    \caption{Average PSNR gains (dB) of PCA + RDO over Direct ($\Delta_D$) and PCA ($\Delta_P$).
    For each codec and dataset, gains are computed over the listed bpppc interval shared by all three configurations.
    Dashes indicate that no common interval exists.}
    \label{tab:supp-classical-rdo-gains}
    \small
    \setlength{\tabcolsep}{2.5pt}
    \renewcommand{\arraystretch}{1.15}
    \begin{tabular}{@{}l crr crr crr@{}}
        \toprule
        & \multicolumn{3}{c}{VVC} & \multicolumn{3}{c}{AV1} & \multicolumn{3}{c}{JPEG2000} \\
        \cmidrule(lr){2-4}\cmidrule(lr){5-7}\cmidrule(lr){8-10}
        Dataset & bpppc interval & $\Delta_D$ & $\Delta_P$ & bpppc interval & $\Delta_D$ & $\Delta_P$ & bpppc interval & $\Delta_D$ & $\Delta_P$ \\
        \midrule
        CAVE & $[0.00549,\,0.05580]$ & $+2.46$ & $+5.30$ & $[0.02032,\,0.11820]$ & $+10.04$ & $+5.10$ & $[0.24921,\,0.31803]$ & $+6.95$ & $+3.92$ \\
        FVGNET & $[0.00136,\,0.00371]$ & $+3.81$ & $+6.92$ & --- & --- & --- & --- & --- & --- \\
        KAUST & $[0.00608,\,0.06784]$ & $+5.23$ & $+6.50$ & $[0.02809,\,0.10275]$ & $+11.00$ & $+7.77$ & $[0.24858,\,0.26934]$ & $+8.09$ & $+4.52$ \\
        ICVL & $[0.00452,\,0.01537]$ & $+5.06$ & $+7.45$ & $[0.00757,\,0.06568]$ & $+13.65$ & $+8.66$ & --- & --- & --- \\
        Indian Pines & $[0.01662,\,0.16282]$ & $+6.25$ & $+3.56$ & $[0.04008,\,0.19034]$ & $+12.05$ & $+3.03$ & $[0.25199,\,0.25666]$ & $+7.99$ & $+0.01$ \\
        Jasper Ridge & $[0.02908,\,0.12287]$ & $+5.46$ & $+7.98$ & $[0.12738,\,0.22586]$ & $+18.61$ & $+3.96$ & $[0.26413,\,0.36238]$ & $+23.47$ & $+0.83$ \\
        Pavia University & $[0.00247,\,0.05382]$ & $+3.13$ & $+1.42$ & $[0.04050,\,0.11290]$ & $+14.76$ & $+1.14$ & $[0.24792,\,0.58084]$ & $+15.95$ & $+1.80$ \\
        Cuprite & --- & --- & --- & $[0.01604,\,0.15018]$ & $+14.14$ & $+7.28$ & $[0.24716,\,0.34383]$ & $+17.47$ & $+2.39$ \\
        \bottomrule
    \end{tabular}
\end{table}

%% file: sections/supp_hp_psnr.tex
\section{Detailed \sys-HP Results}
\label{supp:hp}

\input{tables/supp_hp_pairwise_psnr}

\subsection{Per-Dataset PSNR Results}
\label{supp:hp-numerical}
Table~\ref{tab:supp-hp-pairwise} reports the PSNR gains of \sys-HP over the six baselines in Fig.~\ref{fig:ZSHSI-HP_PSNR}.
For each method, we first average bitrate and mean per-band PSNR across all images in a dataset at each quality level or RDO weight.
These averaged points form a PSNR-rate curve for each method and dataset, from which we retain the nondominated points and linearly interpolate PSNR in log-bitrate space.
All comparisons within a dataset use the same bitrate interval $[r_{\min},r_{\max}]$, reported in the second column.
We use the intersection of the measured bitrate ranges of all methods when available.
Otherwise, we select the largest subset of baselines sharing a nonempty interval with \sys-HP.
For each baseline $b$, the average PSNR gain is calculated as
\begin{equation}
\Delta_b =
\frac{\displaystyle\int_{\log r_{\min}}^{\log r_{\max}}
\left[P_{\sys\text{-HP}}(e^u)-P_b(e^u)\right]\,du}
{\log r_{\max}-\log r_{\min}},
\end{equation}
where $P_m(r)$ denotes the interpolated PSNR of method $m$ at bitrate $r$.
We compute the integral using the trapezoidal rule over all curve breakpoints and interval endpoints, which is exact for the piecewise-linear interpolation.

\sys-HP achieves positive PSNR gains in all 46 reported comparisons.
The gains range from $0.76$ to $6.28$~dB over VVC, $0.08$ to $6.70$~dB over DCVC-RT, and $4.63$ to $9.76$~dB over SSF2020.
Compared with Cheng2020, mean-scale HP, and scale HP, the gains range from $4.59$ to $13.92$~dB.
On FVGNET, scale HP has no overlapping bitrate range with \sys-HP, while the remaining five baselines share only a narrow interval of $[0.00650,0.00677]$~bpppc.
On Cuprite, VVC does not overlap the interval shared by \sys-HP and the other five baselines.
These two excluded comparisons are indicated by dashes in the table.

\subsection{Compression and Reconstruction Time}
\label{supp:hp-time}
\input{tables/supp_hp_runtime}
Each GPU-assisted compression and reconstruction job uses one NVIDIA RTX 6000 Ada GPU and one CPU core.
For each image, \sys-HP computes PCA and the six coding options once, including candidate encoding and decoding required by RDO.
We then evaluate $N_{\alpha}$ RDO weights, generating a complete packet and independently reconstructing the image from each packet.
The average processing time per rate setting is
\begin{equation}
\overline{T}=\frac{T_{\mathrm{shared}}+\sum_{j=1}^{N_{\alpha}}
\bigl(T_{\mathrm{search+write},j}+T_{\mathrm{decode},j}\bigr)}{N_{\alpha}},
\end{equation}
where $T_{\mathrm{shared}}$ includes PCA, candidate encoding and decoding, and shared RDO preparation.
We average the resulting per-image times across each dataset.
These measurements represent amortized processing time over a complete rate sweep rather than the latency of independently compressing an image at a single rate.
Neural network operations run on the GPU, while PCA, RDO, entropy coding, and inverse PCA run on the CPU.

For Scale HP, Mean-scale HP, Cheng2020, SSF2020, and DCVC-RT, neural encoding and decoding run on the GPU, while input preparation, entropy coding, packet I/O, and HSI reconstruction use the CPU.
VVC runs entirely on the CPU because the evaluated VTM reference implementation does not support GPU acceleration in our pipeline.

%% file: tables/supp_hp_pairwise_psnr.tex
\begin{table}[!htbp]
\centering
\small
\caption{Average PSNR gains (dB) of ZSHSI-HP over six baselines.
All comparisons within each dataset use the same bitrate interval.
Dashes indicate baselines excluded from the shared interval due to insufficient bitrate overlap.}
\label{tab:supp-hp-pairwise}
\setlength{\tabcolsep}{3pt}
\renewcommand{\arraystretch}{1.15}
\begin{tabular*}{\textwidth}{@{\extracolsep{\fill}}lcrrrrrr@{}}
\toprule
Dataset & bpppc interval & VVC & DCVC-RT & SSF2020 & Cheng2020 & Mean-scale & Scale \\
 &  &  &  &  &  & HP & HP \\
\midrule
CAVE & $[0.01954,\,0.02889]$ & +0.76 & +0.08 & +4.72 & +4.59 & +6.54 & +8.70 \\
FVGNET & $[0.00650,\,0.00677]$ & +1.81 & +0.77 & +5.92 & +5.38 & +7.71 & --- \\
KAUST & $[0.02450,\,0.07214]$ & +3.19 & +1.93 & +4.63 & +4.93 & +6.08 & +6.96 \\
ICVL & $[0.01240,\,0.01634]$ & +4.10 & +4.62 & +7.90 & +9.22 & +10.83 & +13.92 \\
\midrule
Indian Pines & $[0.02852,\,0.09257]$ & +6.28 & +5.91 & +9.76 & +8.60 & +9.17 & +10.51 \\
Jasper Ridge & $[0.06738,\,0.09339]$ & +4.17 & +4.30 & +8.39 & +11.55 & +12.47 & +12.88 \\
Pavia University & $[0.04131,\,0.06536]$ & +2.27 & +3.26 & +4.80 & +9.29 & +9.93 & +10.30 \\
Cuprite & $[0.01164,\,0.01789]$ & --- & +6.70 & +8.70 & +8.02 & +8.74 & +12.19 \\
\bottomrule
\end{tabular*}
\end{table}

%% file: tables/supp_hp_runtime.tex
\begin{table}[!htbp]
\centering\small
\caption{Average compression and reconstruction times (seconds) for the methods in Fig.~\ref{fig:ZSHSI-HP_PSNR}. Results are averaged across compression configurations and images within each dataset.}
\label{tab:supp-hp-time}
\setlength{\tabcolsep}{4pt}
\begin{tabular*}{\textwidth}{@{\extracolsep{\fill}}lrrrrrrr@{}}
\toprule
Dataset & Scale HP & Mean-scale HP & Cheng2020 & SSF2020 & DCVC-RT & VVC & \sys-HP \\
\midrule
CAVE & 0.60 & 0.63 & 48.03 & 1.10 & 1.01 & 213.80 & 39.16 \\
FVGNET & 3.57 & 3.79 & 299.69 & 6.60 & 4.41 & 1,175.50 & 45.23 \\
KAUST & 0.66 & 0.69 & 52.45 & 1.16 & 1.07 & 368.89 & 37.19 \\
ICVL & 0.59 & 0.63 & 48.05 & 1.09 & 1.01 & 135.03 & 33.40 \\
Indian Pines & 1.05 & 1.09 & 42.05 & 3.07 & 3.62 & 188.54 & 2.48 \\
Jasper Ridge & 0.89 & 0.92 & 18.81 & 2.20 & 3.54 & 130.18 & 1.19 \\
Pavia University & 1.90 & 2.03 & 143.20 & 3.46 & 2.57 & 628.23 & 18.79 \\
Cuprite & 1.21 & 1.27 & 52.66 & 2.94 & 3.41 & 63.15 & 4.11 \\
\bottomrule
\end{tabular*}
\end{table}

%% file: sections/supp_inr_psnr.tex
\section{Detailed \sys-INR Results}
\label{supp:inr}

\input{tables/supp_inr_gain_matrix}

\subsection{Per-Dataset PSNR Results}
\label{supp:inr-numerical}
Table~\ref{tab:supp-inr-gains} reports the average PSNR gains of \sys-INR with $K$=12 (K12) and $K$=24 (K24) retained PCA coefficient maps over six baselines, based on the curves in Fig.~\ref{fig:ZSHSI-INR_PSNR}.
Following Sec.~\ref{supp:hp-numerical}, we first average bitrate and PSNR across images within each dataset to construct PSNR-rate curves.
We then retain nondominated points, linearly interpolate PSNR in log-bitrate space, and compute the average PSNR difference from each baseline over a shared bitrate interval.
For each dataset, the interval reported in the second column is shared by both K12 and K24 and all included baselines.
When no common interval exists across all methods, we select the largest subset of baselines sharing an overlapping interval with both ranks.
Cool-Chic and GS-HSI are excluded from the selected intervals on FVGNET, Indian Pines, and Jasper Ridge, as indicated by dashes.

K12 achieves positive average PSNR gains in all 42 reported comparisons, ranging from $4.64$ to $29.23$~dB.
K24 achieves positive gains in 39 of 42 comparisons.
On all four natural-image datasets, both configurations outperform every included baseline, with their average PSNR gains differing by at most $0.52$~dB.
On the remote-sensing datasets, K12 consistently achieves larger gains than K24, with the largest difference observed on Jasper Ridge.
On this dataset, K24 falls below HINER, LoR-SGS, and LR-GS by $8.53$, $6.52$, and $6.69$~dB, respectively, while K12 outperforms all included baselines.

\subsection{Compression and Reconstruction Time}
\label{supp:inr-time}
\input{tables/supp_inr_runtime}

Table~\ref{tab:supp-inr-time} reports the average compression and reconstruction times for the methods in Fig.~\ref{fig:ZSHSI-INR_PSNR}.
We first average the times across compression configurations for each image and then across images within each dataset.
Each compression and reconstruction job uses one NVIDIA RTX 6000 Ada GPU and one CPU core.

For \sys-INR K12/K24, the measured time includes CPU-based PCA and coefficient normalization, 4,000 GPU optimization updates, and CPU-based entropy coding, packet I/O, and reconstruction with inverse PCA.
For Cool-Chic, each HSI is divided into consecutive three-band groups, with a separate RGB codec fitted to each group using 10,000 GPU optimization iterations.
Entropy coding and reconstruction are performed on the CPU.
For HINER and HINER++, models are trained on the GPU for 300 epochs per image and network configuration, followed by CPU-based parameter export, entropy coding, and full-HSI reconstruction.
For LoR-SGS, LR-GS, and GS-HSI+ANS, representation fitting and reconstruction run on the GPU, while preprocessing, entropy coding, and packet I/O run on the CPU.

%% file: tables/supp_inr_gain_matrix.tex
\begin{table}[!htbp]
\centering
\small
\caption{Average PSNR gains (dB) of ZSHSI-INR over six baselines for (a) K12 and (b) K24. All comparisons within each dataset use the same bpppc interval listed in the second column. Gains are averaged over log-bitrate using the curves in Fig.~\ref{fig:ZSHSI-INR_PSNR}. Dashes indicate baselines excluded due to insufficient bitrate overlap.}
\label{tab:supp-inr-gains}
\setlength{\tabcolsep}{3pt}
\renewcommand{\arraystretch}{1.13}
\begin{tabular*}{\textwidth}{@{\extracolsep{\fill}}lcrrrrrr@{}}
\toprule
Dataset & bpppc interval & Cool-Chic & HINER & HINER++ & LoR-SGS & LR-GS & GS-HSI \\
& & & & & & & (ANS) \\
\midrule
\multicolumn{8}{c}{\textbf{(a) ZSHSI-INR K12}} \\
\midrule
CAVE & $[0.02324,\,0.03176]$ & +4.64 & +6.88 & +21.59 & +10.98 & +12.50 & +11.96 \\
FVGNET & $[0.00385,\,0.00908]$ & --- & +11.00 & +11.94 & +8.97 & +12.64 & --- \\
KAUST & $[0.02120,\,0.02954]$ & +6.23 & +7.53 & +19.54 & +11.03 & +15.27 & +13.05 \\
ICVL & $[0.02308,\,0.02521]$ & +9.88 & +10.91 & +29.23 & +14.55 & +15.48 & +16.47 \\
Indian Pines & $[0.03582,\,0.03825]$ & --- & +10.09 & +18.87 & +7.00 & +6.30 & --- \\
Jasper Ridge & $[0.04767,\,0.04971]$ & --- & +8.59 & +19.99 & +10.61 & +10.44 & --- \\
Pavia University & $[0.01780,\,0.03569]$ & +10.68 & +5.93 & +6.50 & +10.86 & +10.92 & +13.06 \\
Cuprite & $[0.02481,\,0.02629]$ & +17.73 & +8.01 & +15.57 & +9.54 & +15.16 & +17.44 \\
\midrule
\multicolumn{8}{c}{\textbf{(b) ZSHSI-INR K24}} \\
\midrule
CAVE & $[0.02324,\,0.03176]$ & +5.16 & +7.40 & +22.10 & +11.50 & +13.02 & +12.48 \\
FVGNET & $[0.00385,\,0.00908]$ & --- & +10.85 & +11.79 & +8.82 & +12.49 & --- \\
KAUST & $[0.02120,\,0.02954]$ & +5.89 & +7.19 & +19.20 & +10.69 & +14.93 & +12.71 \\
ICVL & $[0.02308,\,0.02521]$ & +9.74 & +10.78 & +29.09 & +14.41 & +15.34 & +16.33 \\
Indian Pines & $[0.03582,\,0.03825]$ & --- & +9.46 & +18.24 & +6.38 & +5.67 & --- \\
Jasper Ridge & $[0.04767,\,0.04971]$ & --- & -8.53 & +2.87 & -6.52 & -6.69 & --- \\
Pavia University & $[0.01780,\,0.03569]$ & +10.46 & +5.71 & +6.28 & +10.65 & +10.71 & +12.85 \\
Cuprite & $[0.02481,\,0.02629]$ & +13.95 & +4.23 & +11.79 & +5.76 & +11.38 & +13.67 \\
\bottomrule
\end{tabular*}
\end{table}

%% file: tables/supp_inr_runtime.tex
\begin{table}[!htbp]
\centering\small
\caption{Average compression and reconstruction times (seconds) for the methods in Fig.~\ref{fig:ZSHSI-INR_PSNR}. Results are averaged across compression configurations and images within each dataset.}
\label{tab:supp-inr-time}
\setlength{\tabcolsep}{3pt}
\begin{tabular*}{\textwidth}{@{\extracolsep{\fill}}lrrrrrrrr@{}}
\toprule
Dataset & \shortstack{\sys-INR\\K12} & \shortstack{\sys-INR\\K24} & Cool-Chic & HINER & HINER++ & LoR-SGS & LR-GS & \shortstack{GS-HSI\\+ ANS} \\
\midrule
CAVE & 90.2 & 95.8 & 1,744.5 & 22.0 & 418.7 & 93.0 & 88.7 & 339.3 \\
FVGNET & 100.6 & 115.6 & 10,797.4 & 141.5 & 1,086.7 & 485.5 & 754.2 & 2,105.2 \\
KAUST & 86.4 & 94.1 & 1,904.5 & 24.0 & 432.6 & 99.2 & 99.9 & 370.1 \\
ICVL & 85.5 & 93.2 & 1,743.2 & 21.9 & 419.4 & 61.5 & 88.6 & 338.6 \\
Indian Pines & 86.6 & 89.3 & 10,032.5 & 128.0 & 1,058.5 & 42.1 & 63.5 & 1,971.7 \\
Jasper Ridge & 83.1 & 86.0 & 9,822.3 & 125.9 & 891.5 & 20.7 & 63.0 & 1,932.8 \\
Pavia University & 110.7 & 108.2 & 5,500.7 & 71.6 & 879.4 & 350.1 & 308.7 & 1,066.9 \\
Cuprite & 86.9 & 88.8 & 9,479.9 & 121.3 & 1,005.8 & 115.0 & 96.2 & 1,898.8 \\
\bottomrule
\end{tabular*}
\end{table}